# Stretch at Rupture of Phantom Networks Described by Constrained Fluctuation

Yuichi Masubuchi[1] and Ralf Everaers[2]

[1]Department of Materials Physics, Nagoya University, Nagoya 464-8603, Japan
[2]École Normale Supérieure de Lyon, 69364 Lyon Cedex 07, France
E-mail: mas@mp.pse.nagoya-u.ac.jp

## Abstract

A series of phantom chain simulations has demonstrated that the stretch at break $\lambda_b$ of networks made from star prepolymers with monodisperse arms draws a master curve when plotted against the cycle-rank density $\xi$, for various arm numbers $f$ and conversion ratios $p$. This study proposes a theoretical description of this $\lambda_b$–$\xi$ relation, summarized approximately as $\lambda_b = C[(\xi + 1)/\xi]^{1/2}$ with a single fitting constant $C$. We start from phantom network theory, in which the root-mean-square strand extension $w_0$ of a perfect network is set by the front factor $1 - 2/f$. Combining it with an empirical relation between $w_0$ and $\xi$ found in the simulations, and considering the extreme-value statistics of the strand extension, we obtain a theoretical expression for the stretch at the first strand scission $\lambda_{\text{first}}$. With the measured $w_0$ and the number of load-bearing strands, this expression reproduces $\lambda_{\text{first}}$ within a few percent without any fitting parameter. Since we also find that $\lambda_b$ is nearly proportional to $\lambda_{\text{first}}$ at fixed system size and bead density, we obtain the final formula for $\lambda_b$ as a function of $\xi$. Comparison with an independent-strand affine cutoff model without network rearrangement shows that progressive truncation of the initial distribution alone produces a stress maximum, but systematically overestimates $\lambda_b$ and cannot capture the eventual loss of percolation. The formula and the underlying strand-extension statistics are examined with more than 30,000 simulations, which also vary the system size, the strand length, and the prepolymer density. The theory captures the size dependence of first scission and the effect of strand length, whereas at low bead density the tail of the extension distribution becomes heavier relative to its width, and the constant relating $w_0$ to the extreme changes.

## 1. Introduction

The fracture of polymer networks has been studied extensively, yet the link between network structure and measured rupture characteristics remains unestablished[1–5]. Theories of rubber elasticity describe how the modulus follows from the connectivity[6–11], but little about failure. For instance, conventional theories offer no account of how the branch-point functionality $f$ and the conversion ratio $p$ enter. Both are known to matter; experiments on end-linked gels find the ultimate elongation to depend on the conversion ratio and on the prepolymer architecture[12–14], and coarse-grained simulations of phantom chain networks resolve the same dependences directly,[15,16] with the stretch at break varying by more than a factor of two as $f$ and $p$ are changed.

A route to organizing these dependences has been proposed[17,18]. The cycle-rank density $\xi$, which measures the number of independent closed loops per network node, is determined by $f$ and $p$ through the Miller–Macosko construction[19,20] and quantifies how much connectivity actually bears load. Phantom chain simulations show that the stretch at break $\lambda_b$ collapses onto a master curve when plotted against $\xi$, and so do the stress at break and the work for rupture after appropriate normalization, for networks made from star prepolymers of various functionality[17,21], from mixtures of functionalities[22], and from linear prepolymers with multifunctional linkers[18]. Similar dependences on the cycle rank are found for various prepolymer concentrations[23] and strand lengths[24,25] , although the master curves are modified by these parameters.

The $\lambda_b$–$\xi$ relation has been described phenomenologically[26,27]; the master curve was explained by a mechanical model in which a bottleneck strand carries the load in series with an effective medium whose compliance decreases with $\xi$. The model reproduces the data with two adjusted constants, but it does not indicate which strand fails, when, or why the cycle rank should set the medium compliance. Although no literature is found for the $\lambda_b$–$\xi$ relation, weakest-link reasoning[28–31] has long been applied to brittle failure, and statistical theories of network damage that propagate the whole chain distribution have been developed in detail; those are mean-field treatments, constructing the average stress response from the evolving distribution. Discrete network simulations[32] have shown that failure requires only a small and spatially localized fraction of scissions, and that three-chain and eight-chain models miss the onset of damage precisely because they discard the heterogeneity of strand stretch. Nevertheless, a microscopic account of the collapse itself remains missing.

In this study, we examine that question using phantom chain simulations of networks relaxed to their ground state by energy minimization, where tension is uniform along each strand, and the distribution of strand extensions can be measured directly. We start from an argument connecting the maximum extensibility of a network to the front factor of the phantom model, compare it with the simulated stretch at break, and find that it overestimates the stretch at break for a reason of principle: damage begins when the most extended strand breaks, not the typical one. We then replace the mean by the extreme of the extension distribution, and examine how far the resulting description can be taken and where it breaks down. Details are described below.

## 2. Theory

We begin by connecting the maximum extensibility of a network to the front factor of the phantom network model[9]. In the junction-affine model, the instantaneous strand extensions deform affinely, and the modulus is $G_{\mathrm{aff}} = \rho_s k_B T$, with $\rho_s$ the strand number density. The phantom model instead allows the junctions to fluctuate, and only the mean strand extensions deform affinely, which gives $G_{\mathrm{ph}} = (1 - 2/f)\rho_s k_B T$. Writing the instantaneous end-to-end vector of a strand as $\boldsymbol{r} = \boldsymbol{R} + \delta\boldsymbol{r}$, where $\boldsymbol{R}$ is the quenched mean extension and $\delta\boldsymbol{r}$ is the thermal fluctuation, the front factor $\gamma = 1 - 2/f$ represents the frozen fraction in the ensemble average, $\langle R^2 \rangle = \gamma \langle r^2 \rangle$. Under thermal energy $k_B T$, a junction connected to $f$ entropic springs of stiffness $k = 3k_B T/\langle r^2 \rangle$ fluctuates by $\langle \delta r_X^2 \rangle = k_B T/(fk)$. If the fluctuations of the two junctions at the ends of a strand are uncorrelated, the strand extension fluctuates by

$$\langle \delta r^2 \rangle = \frac{2}{f} \langle r^2 \rangle \qquad (1)$$

Because this fluctuation is strain independent within the phantom approximation, the ensemble mean square of the affinely deforming part is $(1 - 2/f)\langle r^2 \rangle$. Note that this decomposition holds in the ensemble average rather than as a constraint on each individual strand. For a Gaussian strand of $N_{sK}$ Kuhn segments of length $l_K$, $\langle r^2 \rangle = N_{sK} l_K^2$ in the undeformed state, and the maximum stretch of a typical strand is the ratio of the contour length $L = l_K N_{sK}$ to the undeformed mean strand extension,

$$\lambda_{\text{max}} = \frac{l_K N_{sK}}{\sqrt{(1 - 2/f)\, N_{sK} l_K^2}} = \sqrt{\frac{N_{sK}}{1 - 2/f}} \qquad (2)$$

Equation (2) is for defect-free networks. At conversion ratio $p < 1$, a junction of nominal functionality $f$ carries unreacted arms that neither transmit tension nor restrain its fluctuations. Keeping the structure of the argument, we replace the idealized mean extension by $w_0$, the root-mean-square end-to-end distance of the backbone strands in the energy-minimized ground state, which depends on $f$ and $p$:

$$\lambda_{\text{max}} = \frac{l_K N_{sK}}{w_0} \qquad (3)$$

Equation (3) reduces to Eq. (2) when the network is perfect, because energy minimization removes the junction fluctuations, and each strand sits at its mean extension, whose ensemble mean square is $(1 - 2/f)\langle r^2 \rangle$ as noted above. The quantity $w_0$ is a property of the ground state, measured before any deformation is applied and independent of the rupture data; in terms of the constrained-fluctuation notation, $w_0^2/(N_{sK} l_K^2)$ acts as an effective frozen fraction $\gamma_{\text{eff}}$ of the imperfect network.

Equations (2) and (3) describe when the typical strand reaches its limit, whereas the first scission occurs as soon as the most extended strand breaks. In the energy-minimized ground state, the tension is uniform along a strand, and every bond within it carries the same extension. A bond therefore breaks when the end-to-end distance of its strand reaches the critical value, and we define the first-scission stretch $\lambda_{\text{first}}$ by

$$r_{\text{max}}(\lambda_{\text{first}}) = l_K N_{sK} \qquad (4)$$

where $r_{\text{max}}$ is the largest end-to-end distance among the $M_{\text{ls}}$ strands of the elastic backbone. Let $P(r; \lambda)$ be the distribution of backbone strand extensions at stretch $\lambda$, with root-mean-square width $w(\lambda)$. For a Gaussian tail, the survival probability decays as $\exp(-r^2/2s^2)$, with $s$ the standard deviation along the direction that dominates the tail, and the largest of $M_{\text{ls}}$ independent samples lies where $M_{\text{ls}}$ times this probability is of order unity. To leading order in large $M_{\text{ls}}$,

$$r_{\text{max}}(\lambda) \simeq A(\lambda)\, w(\lambda) \sqrt{2 \ln M_{\text{ls}}} \qquad (5)$$

The factor $\sqrt{2 \ln M_{\text{ls}}}$ follows from the Gaussian tail. The coefficient $A(\lambda) = s/w$ is fixed by the anisotropy of the strained distribution. Under volume-conserving uniaxial stretch, an initially isotropic distribution deforms as $(x, y, z) \rightarrow (\lambda x, y/\sqrt{\lambda}, z/\sqrt{\lambda})$, and the component variances become $\lambda^2 w_0^2/3$ along the stretch axis and $w_0^2/(3\lambda)$ in the transverse directions. The root-mean-square width then becomes

$$\frac{w(\lambda)}{w_0} = \sqrt{\frac{\lambda^3 + 2}{3\lambda}} \qquad (6)$$

Because the tail is dominated by the stretch axis with $s = \lambda w_0/\sqrt{3}$,

$$A(\lambda) = \sqrt{\frac{\lambda^3}{\lambda^3 + 2}} \qquad (7)$$

Substituting Eqs. (5)–(7) into Eq. (4), the widening factor and the anisotropy coefficient combine as $A(\lambda)w(\lambda) = w_0\lambda/\sqrt{3}$, and the criterion collapses to

$$\lambda_{\text{first}} = \frac{\sqrt{3}\, l_K N_{sK}}{w_0\sqrt{2\ln M_{\text{ls}}}} = \sqrt{\frac{3}{2\ln M_{\text{ls}}}}\, \lambda_{\text{max}} \qquad (8)$$

Note that the same leading result follows directly if one considers only the stretch-direction Cartesian component $X$ of the undeformed strand vectors, which is Gaussian with variance $w_0^2/3$ and expands affinely as $\lambda X$. Equation (5) is the leading asymptotic term of the extreme-value expansion, and Eq. (7) is a second-moment relation. Although neither is exact, their combination in Eq. (8) describes the simulation results well, as shown later, where the finite-size correction to Eq. (5) is also examined.

To compare networks of different functionality and conversion, and to connect with the $\lambda_b$–$\xi$ master curves of earlier work[17,21], we use the cycle-rank density $\xi$. In graph theory, the integer cycle rank of a graph with $E$ edges and $V$ vertices for a single connected component is $E - V + 1$, the number of independent cycles. Following the convention of earlier studies[17,19,20] , we evaluate $\xi$ per initial star prepolymer from the largest connected component as $\xi = (E_{\text{giant}} - V_{\text{giant}})/V_{\text{initial}}$, where $V_{\text{initial}}$ is the initial number of star prepolymers. The value of $\xi$ obtained in such a way is consistent with the Miller–Macosko mean-field construction[17,19,20], and for the examined well-percolated networks, $V_{\text{initial}} \sim V_{\text{giant}}$. Nevertheless, a perfect $f$-functional network has $\xi = (f - 2)/2$; the networks studied here fall well below that limit, from $\xi = 0.02$ at $f = 3, p = 0.6$ to $\xi = 2.80$ at $f = 8, p = 0.95$. To carry this departure from the perfect network into Eq. (3), we write

$$\frac{w_0^2}{N_{sK} l_K^2} = c\, \frac{\xi}{\xi + 1} \qquad (9)$$

where $\xi/(\xi + 1)$ reduces to $1 - 2/f$ for a perfect $f$-functional network being identical in form to the phantom front factor, and $c$ is a fitting parameter. Combining Eqs. (8) and (9),

$$\lambda_{\text{first}} = \sqrt{\frac{3N_{sK}}{2\ln M_{\text{ls}}}} \left(\frac{\xi + 1}{c\,\xi}\right)^{1/2} \qquad (10)$$

## 3. Simulations

The simulation scheme used in this study is essentially the same as in the earlier studies[15,17,21] and the protocol is summarized only briefly. Star prepolymers carrying $f$ arms with $N_a$ beads on each arm are dispersed in a simulation box with periodic boundary conditions at bead number density $\rho$ (with unit bond length $b = 1$). We equilibrate the system using Brownian dynamics with a second-order integration scheme[33]. The beads interact only through connectivity, and the arms are Gaussian bead-spring chains. After equilibration, an end-linking reaction is turned on between prepolymers of two labels, which excludes primary and higher odd-order loops. A strand between network nodes, made of two linked arms, contains $N_s = 2N_a + 1$ bonds. During the reaction, snapshots of the system are stored at conversion ratios $p$ from 0.6 to 0.95. Here, $p$ is the fraction of reacted precursor arms; because each newly formed bond consumes two arms, the average number of connections per star is $fp$ (and $p = 1/f$ corresponds to one connection per star on average). All studied conditions lie above the Flory–Stockmayer gel point $p_c = 1/(f - 1)$. For the primary series ($\rho = 8$, $N_a = 5$, $N_s = 11$), the star number density is $\rho_{\text{star}} = \rho/(1 + fN_a)$, and the prepolymer overlap parameter $\rho_{\text{star}} N_s^{3/2} b^3$ ranges from about 18 at $f = 3$ to 7 at $f = 8$. Replacing $b$ and $N_s$ with $l_K$ and $N_{sK}$ and introducing a critical bond length of scission $b_c^2 = 1.5$, the polymer density corresponds to a dimensionless Kuhn density $n_K = \rho_K l_K^3 \approx \rho b^3/1.5^{1/2} \approx 6.5$. At this substantial overlap, multiple strands connecting the same pair of star centers are not negligible (accounting for roughly 1–20% of occupied strands across conditions) and are retained as distinct edges in the network multigraph.

Each network is energy-minimized by the FIRE-2.0 scheme[34,35], and then stretched uniaxially at constant volume ($\lambda_x = \lambda$, $\lambda_y = \lambda_z = \lambda^{-1/2}$) by alternating affine elongation with energy minimization. Thus, the mechanical properties discussed in this study are at the ground state[36]. In this harmonic phantom model, volume conservation is imposed as part of the deformation protocol to mimic the near-incompressibility of rubbery materials; the harmonic energy itself separates into Cartesian components, which are coupled only through the norm-based breaking criterion below. The stretch is applied in steps of true strain $\varepsilon = \ln \lambda$, and configurations are stored on a uniform grid of 0.1 in $\varepsilon$. Bonds are removed when they exceed the critical length, $b_c^2 = 1.5$, and the true strain of every scission event is recorded with a resolution of 0.01. The quasi-static scheme removes any dependence on stretch rate. For consistency with uniaxial tensile experiments, we monitor the nominal stress $\sigma_n = [\sigma_{xx} - (\sigma_{yy} + \sigma_{zz})/2]/\lambda$, rather than the normal stress difference $\Delta\sigma = \lambda\sigma_n$, where the stress tensor is computed from the all-bond virial $k_b \boldsymbol{b} \otimes \boldsymbol{b}$ (without the energy prefactor $1/2$). From each run, the nominal stress peak gives $\lambda_b$, conventionally reported as the stretch at break, and the earliest strand scission gives $\lambda_{\text{first}}$. We identify the elastic backbone by graph analysis of each stored configuration. Branch points are nodes and strands are edges; bridges are removed by a Tarjan low-link pass[37], and the surviving edges are those lying on at least one cycle. Extension distributions are collected on the backbone alone, since dangling and detached material carries no tension, and $M_{\text{ls}}$ denotes the number of backbone strands.

To test Eq. (10), we examine four series. Although parameter ranges are essentially the same as earlier reports[17,23,24] most results presented below are newly obtained for this study using the common Gaussian strand and the FIRE-2.0 scheme for consistency, whereas the earlier studies employed the Broyden–Fletcher–Goldfarb–Shanno energy-minimization method[38], and some of them utilized FENE strands. The primary series fixes $\rho = 8$ and $N_a = 5$ and varies $f$ from 3 to 8 and $p$ over five values, with 1000 independent realizations for each of the 30 conditions[21]. It spans $\xi$ from 0.02 to 2.80 and $w_0$ by a factor of three. The density series varies $\rho$ over 2,4,16, and 32 at $N_a = 5$, on the same grid in $f$ and $p$, with 50 realizations per condition; with the primary series at $\rho = 8$, five density conditions are collected. In this series, the molecule number is held fixed. $M_{\text{ls}}$ therefore barely moves while $w_0$ changes, which isolates the constant $c$ of Eq. (9). Meanwhile, the size series varies the number of molecules by factors of 1/4,1/2,2,4,10, and 20 relative to the primary series, at $f = 4$ and $p = 0.80$ and $0.95$, with $50$ realizations per condition. In this series, the composition and the bead density are fixed, and only the box grows. Hence, $w_0$ and $\xi$ are basically unchanged while $M_{\mathrm{ls}}$ moves, which isolates $\sqrt{2\ln M_{\mathrm{ls}}}$. The strand-length series varies $N_a$ over $2,3,5,8,10,16,20,$ and $32$ at $\rho = 8$, on the same grid in $f$ and $p$.

Figure 1 illustrates the procedure for a network with $f = 4$ and $p = 0.80$ in the primary series. Panel (a) shows one realization in the undeformed state (i), at the first scission (ii), just after the stress peak (iii), and after the loss of percolation (iv). The snapshots are drawn at the same magnification and placed at their stretch. Panels (b) and (c) show the all-bond nominal stress $\sigma_n$ and the fraction of broken strands (counted from flagged fractured precursor arms). The three characteristic stretches, first scission ($\lambda_{\mathrm{first}}$), nominal-stress maximum ($\lambda_b$), and loss of periodic percolation ($\lambda_{\mathrm{perc}}$), mark distinct stages of failure. The first scission cuts a single strand, $1$ of $6720$, and leaves no visible trace in the stress. At the stress peak, $10$ to $15$ strands, or $0.15$ to $0.22\%$, are broken. The fraction then rises to about $2\%$ at $\lambda_{\mathrm{perc}}$, where the elastic backbone loses percolation along the stretching direction, and the stress drops to zero. After that, the network collapses into a thin layer, as seen in snapshot (iv). This is the expected result of energy minimization for phantom Gaussian strands, which have zero natural length and carry no tension once percolation along the stretching axis is lost.

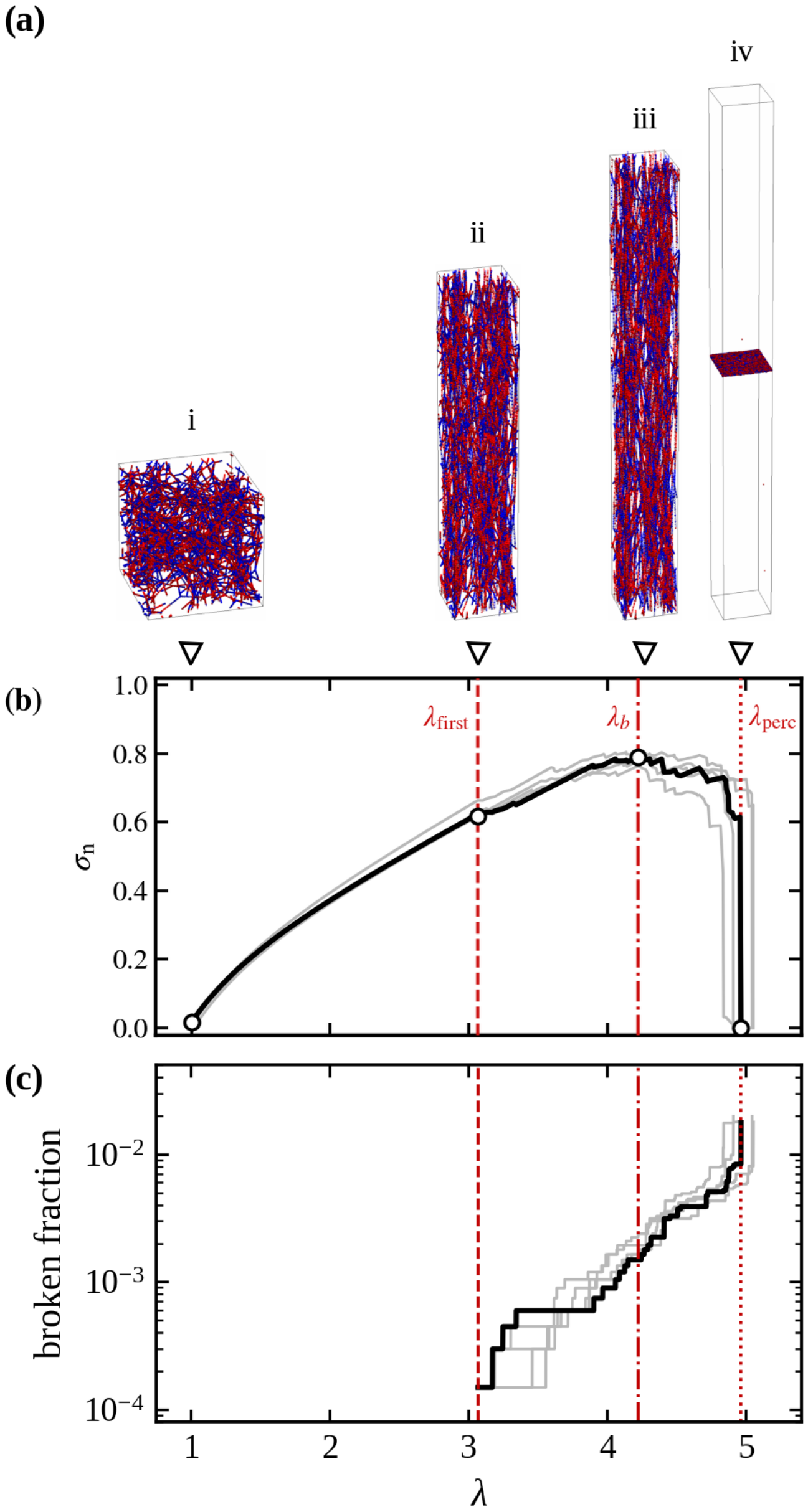

**Figure 1.** Stretching of a network with $f = 4$ and $p = 0.80$. (a) Snapshots of one realization in the undeformed state (i), at the first scission (ii), just after the stress peak (iii), and after the loss of percolation (iv), drawn at the same magnification and placed at their stretch. The two prepolymer species are shown in red and blue. (b) Nominal stress $\sigma_n$ and (c) fraction of broken strands against stretch $\lambda$. The black curves are for the realization in (a), and the grey curves for four other realizations. The vertical lines mark $\lambda_{\text{first}}$, $\lambda_b$, and $\lambda_{\text{perc}}$ of the realization in (a), and the open circles in (b) mark the snapshots.

## 4. Results and Discussion

Figure 2 tests Eq. (9), showing the measured $w_0$ against $\xi$ for the thirty conditions of the primary series (with the same data shown on a log–log scale in the inset to highlight the low-$\xi$ region). The data fall on one curve, indicating that, at fixed bead density and strand length, the width of the ground-state extension distribution is determined by the cycle rank. The dotted curve is Eq. (9) with $c = 1$, the perfect-network value, which overestimates the data for the examined networks with $p < 1$. The thick curve is Eq. (9) with $c = 0.91$, describing most of the examined conditions. However, for $\xi < 0.1$, the data show an upward deviation (clearly visible in the log–log inset), as Eq. (9) requires $w_0 \to 0$ as $\xi \to 0$, whereas a strand retains a finite size. Adding a constant, $c\,\xi/(\xi + 1) + d$, with $c = 0.83$ and $d = 0.04$, removes the discrepancy, as the thin curve demonstrates. Since the improvement is confined to a few $\xi < 0.1$ conditions, we keep the single-parameter form below.

Concerning Eq. (9), Everaers[9] showed that the fluctuation and mean of the strand extension are obtained from the equipartition theorem for networks formed by instantaneous cross-linking of an equilibrium melt, and the argument extends to arbitrary connectivity. In a Gaussian phantom network, the end-to-end vector of a backbone strand fluctuates by $\langle \delta r_e^2 \rangle = b^2 R_e$, where $R_e$ is the effective resistance between its end nodes when each strand is a resistor of magnitude $N_s$. Foster’s theorem[39,40] states that $\sum_e R_e = N_s(V_{\mathrm{bb}} - 1)$ for any network with $E_{\mathrm{bb}}$ backbone strands and $V_{\mathrm{bb}}$ backbone nodes for a single connected component. If the mean-square strand size at formation, $cN_s b^2$, is shared between the fluctuation and the mean extension, the latter is

$$\frac{w_0^2}{N_s b^2} = c\left(1 - \frac{V_{\mathrm{bb}} - 1}{E_{\mathrm{bb}}}\right) \qquad (11)$$

This relation holds exactly on average at fixed topology and does not need the assumption of uncorrelated junction fluctuations behind Eq. (1). The bracket is the cycle rank per backbone strand, $(E_{\mathrm{bb}} - V_{\mathrm{bb}} + 1)/E_{\mathrm{bb}}$; it equals $1 - 2/f$ for a perfect network and is approximated by $\xi/(\xi + 1)$ in Eq. (9). Accordingly, $c$ reflects the mean-square size of the strands at network formation relative to $N_s b^2$, which is unity when an equilibrium melt is cross-linked instantaneously[41]. In the present simulations, the finite reaction radius $a = 0.5$ shortens the linking bond to a mean square of $3a^2/5$ if capture vectors are uniform and independent of the arms, which gives an illustrative geometric estimate $c = (2N_a + 3a^2/5)/N_s \approx 0.92$, close to the fitted value $c = 0.91$. The remaining reduction from the observed value likely reflects gradual network formation during the reaction.

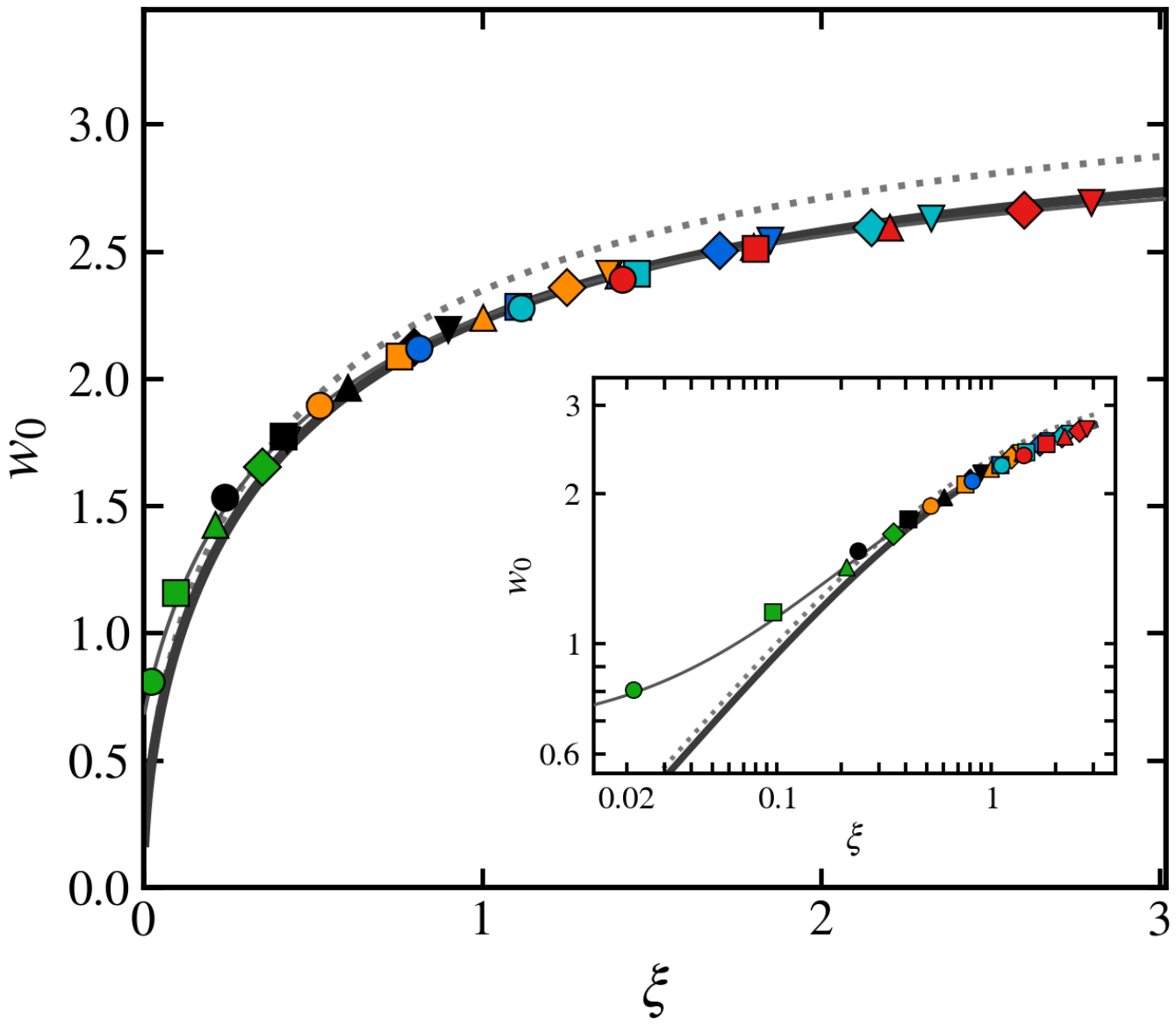

**Figure 2.** Root-mean-square strand extension of the undeformed network, $w_0$, against the cycle-rank density $\xi$, for the primary series. Thick curve, Eq. (9) with $c = 0.91$; thin curve, the same with a constant added, $c = 0.83$ and $d = 0.04$; dotted curve, $c = 1$. The inset shows the same data and curves on a log–log scale to resolve the low-$\xi$ behavior.

Figure 3 shows the measured failure stretches against $\xi$ (with the same data shown on a log–log scale in the inset), with the three expressions of Section 2 evaluated using the $w_0(\xi)$ of Eq. (9) and the measured $M_{\mathrm{ls}}$. Both $\lambda_b$ and $\lambda_{\mathrm{first}}$ follow master curves, and the mean-field estimate of Eq. (3) (solid curve) reproduces their shape while sitting above them by a factor of about two. Applying the extreme-value correction brings the estimate onto $\lambda_{\mathrm{first}}$. When the measured $w_0$ is used in place of Eq. (9), Eq. (8) reproduces the first-scission stretch within a few percent without any fitting parameter. Concerning Eq. (10) with $w_0$ from $\xi$ and the single constant $c$, the deviation becomes slightly larger because Eq. (9) fails for a few $\xi < 0.1$ conditions discussed in Fig. 2 (as also resolved in the log–log inset).

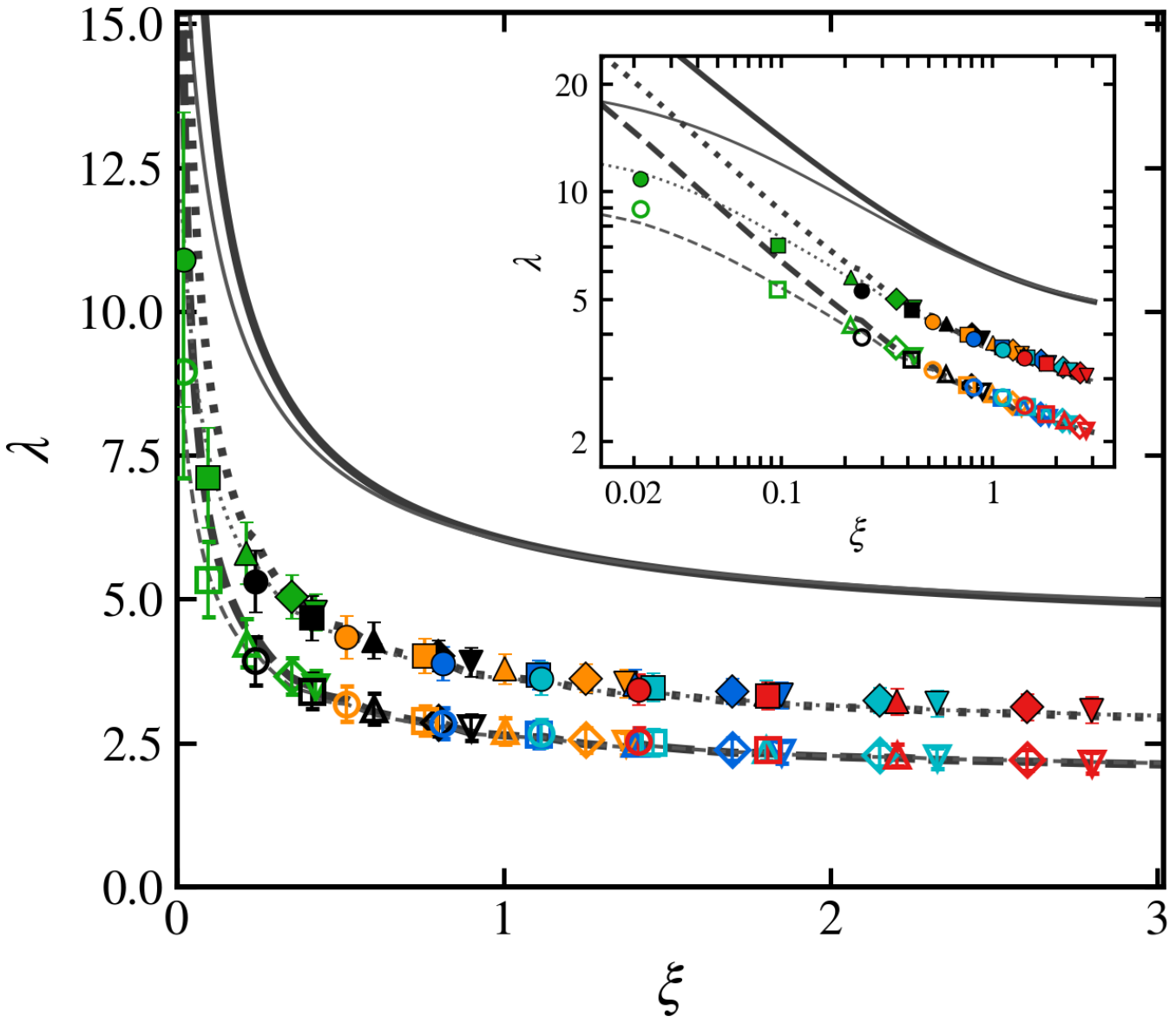

**Figure 3.** Failure stretches against the cycle-rank density. Filled symbols, the stress-peak stretch $\lambda_b$; open symbols, the first-scission stretch $\lambda_{\text{first}}$. Error bars are standard deviations over the realizations of each condition, and the standard error is smaller than the symbol size. Curves: Eq. (3) (solid), Eq. (10) (broken), and Eq. (10) divided by $C_p$ (dotted); thick curves use Eq. (9) with $c$ alone, thin curves retain the constant $d$. The inset shows the same data and curves on a log–log scale to resolve the low-$\xi$ behavior.

Although the theories for $\lambda_{\text{first}}$ (unfilled symbols) do not directly give $\lambda_b$ (filled symbols), the $\lambda$–$\xi$ curves are similar. Indeed, we find that

$$C_p = \lambda_{\text{first}}/\lambda_b = 0.72 \pm 0.02 \qquad (12)$$

is nearly constant across the primary series, $0.72 \pm 0.02$, as shown in Fig. 4. $C_p$ is an empirical constant needed beyond $c$.

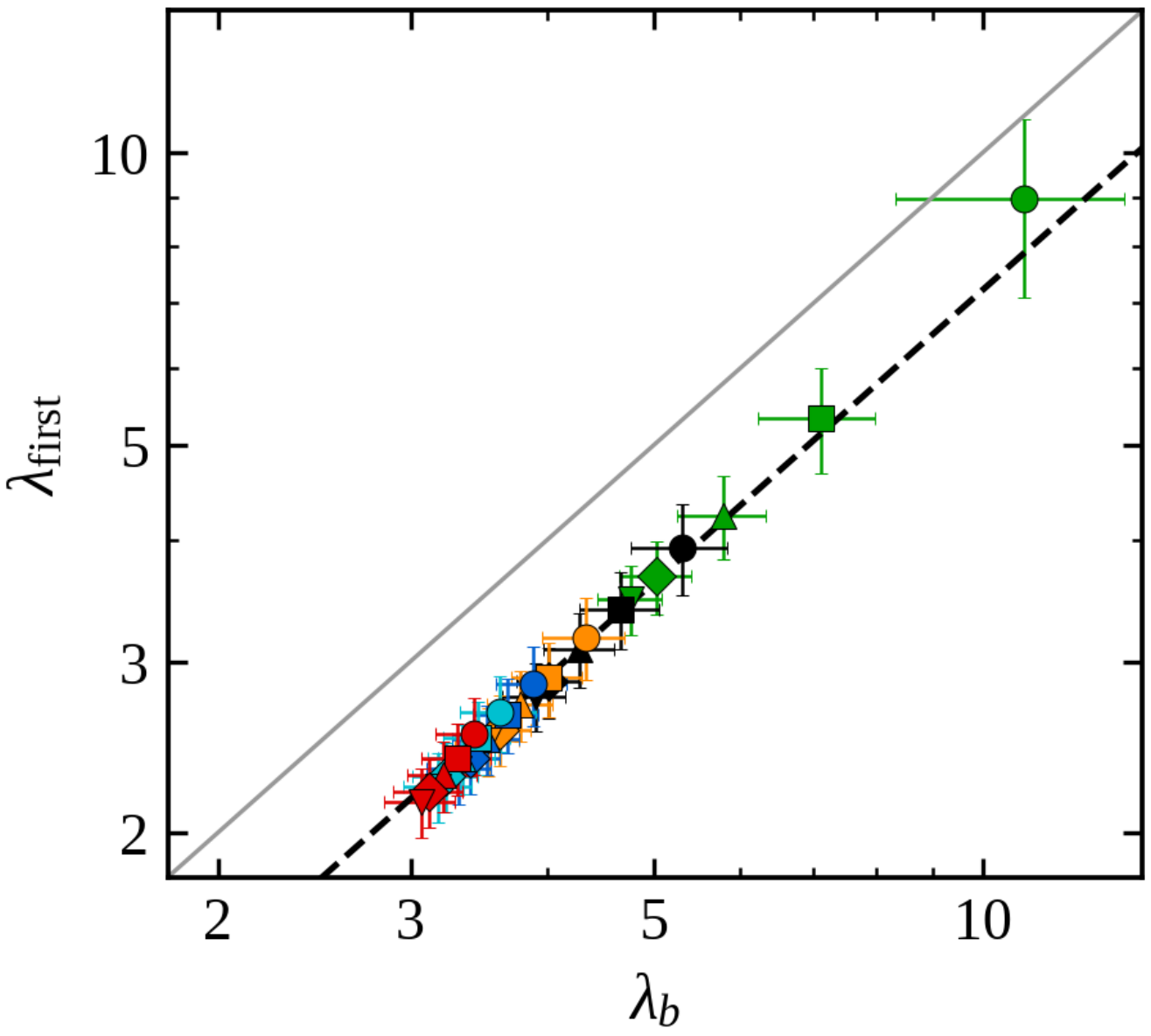

**Figure 4.** First-scission stretch against stress-peak stretch for the primary series shown in Fig. 3. The grey line marks $\lambda_{\mathrm{first}} = \lambda_b$, the broken line $\lambda_{\mathrm{first}} = 0.72\,\lambda_b$. Error bars are standard deviations.

To test whether the interval between $\lambda_{\mathrm{first}}$ and $\lambda_b$ can be understood without network rearrangement, we compare the simulations with a simple independent-strand affine cutoff model. In this baseline model, each initial ground-state strand vector $\boldsymbol{R} = (X, Y, Z)$ deforms affinely as $(\lambda X, Y/\sqrt{\lambda}, Z/\sqrt{\lambda})$ and is irreversibly removed once its stretched norm exceeds $r_c = b_c N_s$, without relaxing the remaining network. The nominal stress of the surviving strands is then

$$\sigma_n^{\mathrm{ind}}(\lambda) = \frac{\kappa}{V} \sum_{i \in \mathrm{surv}(\lambda)} \left( \lambda X_i^2 - \frac{Y_i^2 + Z_i^2}{2\lambda^2} \right) \qquad (13)$$

where $\kappa = 3k_BT/(N_s b^2)$ is the harmonic strand stiffness and $V$ is the box volume. Figure 5(a) compares Eq. (13) directly with the simulated stress–strain curve for the $f = 4, p = 0.80$ network of Fig. 1, using either the measured initial strand vectors (blue dashed curve) or an isotropic Gaussian distribution of width $w_0$ with a parallel cutoff $|X| < r_c/\lambda$ (orange dotted curve). The independent-strand model reproduces the initial elastic response identically up to $\lambda_{\mathrm{first}}$, reflecting that each strand basically follows affine deformation, as shown later. The model exhibits a broad stress plateau and a nominal-stress maximum, as the upper tail of the initial distribution is progressively truncated, even neglecting stress redistribution. However, the peak position is apparently overestimated. Figure 5(b) compares the peak position of the model $\lambda_b^{\mathrm{ind}}$ against the simulated $\lambda_b$ across all thirty conditions of the primary series (two realizations per condition). In every case, the independent-strand model systematically overpredicts $\lambda_b$ by roughly 30% ($\lambda_b^{\mathrm{ind}}/\lambda_b = 1.30 \pm 0.15$). These results show that while tail truncation without rearrangement provides a useful baseline, it cannot quantitatively predict $\lambda_b$: the observed peak occurs earlier than predicted, and connectivity loss is absent from the independent model. Damage-resolved simulations[3,4,42] have reported that a single scission produces a dipolar stress redistribution that loads its neighbors, driving correlated scission in a cascade, and that the correlation between undeformed structure and failure stretch is strong early and weakens once redistribution dominates. Further studies are needed to separate the baseline truncation effect from stress redistribution and to explain how both enter $C_p$, although Eq. (12) is practically convenient.

Figure 5(a) also shows a series model in which a damageable bundle is coupled to an elastic environment. The nominal stress maximum shifts only slightly from the independent-strand model, and remains larger than the simulation. The peak stress is nearly unchanged because the series coupling changes the relation between the effective and imposed stretches while retaining the same stress law. The average deformation amplification considered here therefore accounts for only part of the discrepancy.

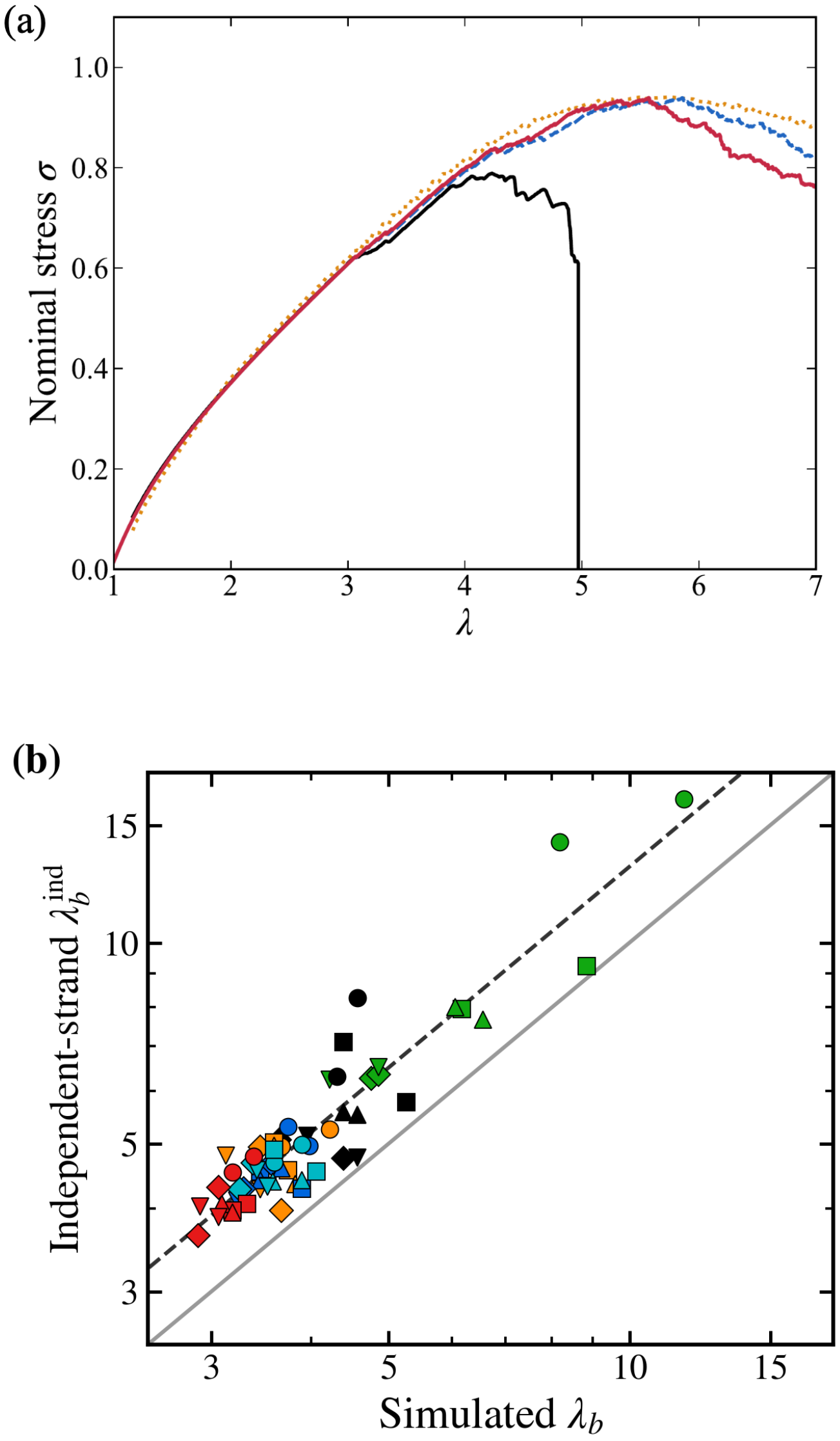

Figure 5. (a) Nominal stress $\sigma_n$ versus imposed stretch $\lambda$ for the $f = 4, p = 0.80$ example. Black solid and orange dotted curves are the digitized simulation and Gaussian reference from the original comparison. The blue dashed curve uses the initial strand vectors and the norm cutoff in the independent model. The red solid curve shows the series damage calculation. (b) Independent-strand peak stretch versus simulated $\lambda_b$ for 60 networks across the 30 primary conditions, with two realizations per condition. The gray solid line denotes equality, and the black dashed line denotes a prediction 30% above the simulated value.

Foster’s theorem[39,40] provides a graph-theoretic bridge between network connectivity and this post-scission relaxation. For each undeformed network, we construct a multigraph of junctions and strands (retaining multiple strands between the same pair of junctions as distinct edges) with oriented incidence matrix $\boldsymbol{B}$ and diagonal stiffness matrix $\boldsymbol{K} = \mathrm{diag}(\kappa_e)$, giving the weighted graph Laplacian $\boldsymbol{L} = \boldsymbol{B}^T \boldsymbol{K} \boldsymbol{B}$. Removing one translational reference node per connected component yields the invertible reduced matrix $\boldsymbol{L}_r$; solving $\boldsymbol{L}_r \boldsymbol{v}_e = \boldsymbol{b}_{e,r}$ for each strand $e$ gives its effective elastic compliance $R_e = \boldsymbol{b}_e^T \boldsymbol{L}^\dagger \boldsymbol{b}_e = \boldsymbol{b}_{e,r}^T \boldsymbol{v}_e$ and dimensionless leverage $\ell_e = \kappa_e R_e \in [0,1]$ (which is purely topological when all strands have equal stiffness $\kappa_e$). The incidence vector specifies the two junctions used for the unit-force test. When a single non-bridge strand $e$ is severed, and the remaining harmonic network relaxes to equilibrium at fixed stretch in the same periodic sector, a rank-one update of the Laplacian yields the exact elastic energy release and nominal-stress drop:

$$\Delta U = -\frac{U_e}{1 - \ell_e}, \qquad \Delta \sigma_n = -\frac{\sigma_{n,e}}{1 - \ell_e} = -\sigma_{n,e} - \frac{\ell_e}{1 - \ell_e}\,\sigma_{n,e} \qquad (14)$$

where $U_e$ and $\sigma_{n,e}$ are the energy and stress carried by strand $e$ just before scission. The first term $(-\sigma_{n,e})$ is the independent-strand contribution of Eq. (13), whereas the second term $(-[\ell_e/(1 - \ell_e)]\,\sigma_{n,e})$ is the additional stress relaxation due to network rearrangement, which vanishes only when $\ell_e = 0$. By Foster’s identity[39,40], the sum of leverages over the largest connected component is purely topological, $\sum_e \ell_e = V_{\mathrm{giant}} - 1$ (verified numerically to $< 10^{-6}$); thus, the mean leverage $\langle \ell_e \rangle$ and the characteristic Foster relaxation amplification $A_F = (1 - \langle \ell_e \rangle)^{-1}$ are fixed by the cycle rank:

$$\langle \ell_e \rangle = \frac{V_{\mathrm{giant}} - 1}{E_{\mathrm{giant}}} \approx \frac{1}{\xi + 1}, \qquad A_F = \frac{1}{1 - \langle \ell_e \rangle} \approx \frac{\xi + 1}{\xi} \qquad (15)$$

Figure 6 (a) confirms this relation across all thirty conditions of the primary series: the mean leverage $\langle \ell_e \rangle$ evaluated on the largest connected component of the initial harmonic graphs collapses onto $1/(\xi + 1)$ without adjustable parameters. Figure 6 (b) plots $C_p = \lambda_{\mathrm{first}}/\lambda_b$ against $A_F$. Rather than being strictly constant, $C_p$ increases systematically and nearly linearly with the Foster amplification across all thirty conditions, following $C_p \approx 0.71 + 0.004\,A_F$. Because the slope is modest, $C_p$ varies by only a few percent over moderate-to-high $\xi$ ($A_F \lesssim 5$), explaining why the single-constant approximation $C_p \approx 0.72$ works well in Figs. 3 and 4. The same Foster resistance identity that sets the quenched width $w_0$ before scission (Eq. 11) thus also explains much of the connectivity dependence of $C_p$ after scission.

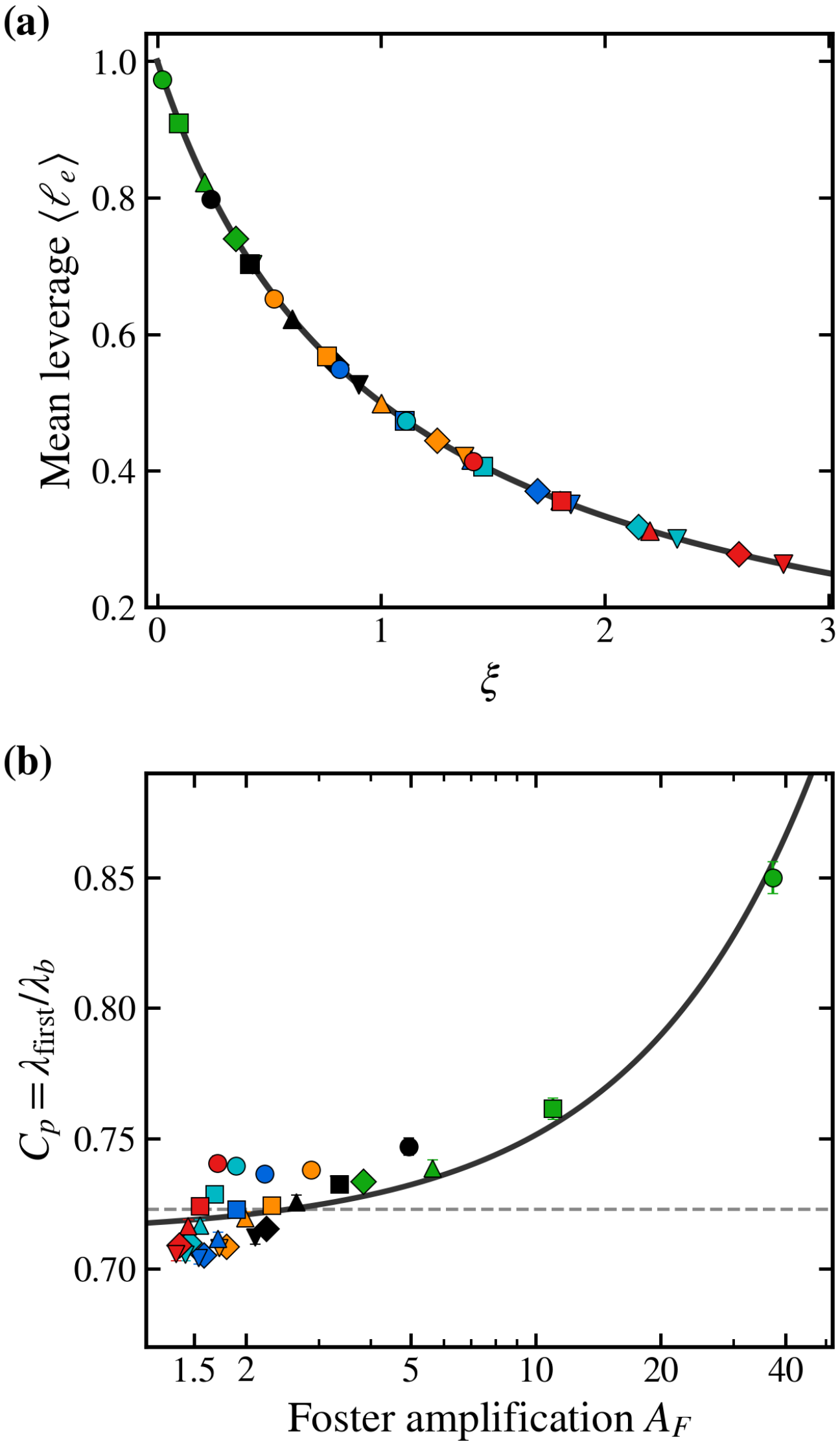

**Figure 6.** Foster’s theorem analysis of post-scission relaxation across the 30 conditions of the primary series (same colors and symbols as Fig. 2). (a) Mean edge leverage $\langle \ell_e \rangle = \langle \kappa_e R_e \rangle$ evaluated on the largest connected component of the initial harmonic graphs (3 realizations per condition) against cycle-rank density $\xi$; the solid curve shows the Foster’s theorem prediction $1/(\xi + 1)$, Eq. (15). (b) Ratio $C_p = \lambda_{\text{first}}/\lambda_b$ against the Foster relaxation amplification $A_F = (1 - \langle \ell_e \rangle)^{-1}$ on a logarithmic abscissa; the solid curve shows the linear fit $C_p = 0.71 + 0.004\, A_F$, and the broken line marks $C_p = 0.72$.

Note, however, that $C_p$ depends on system size. Figure 7 compares the first-scission stretch $\lambda_{first}$ and the nominal stress-peak stretch $\lambda_b$ at different numbers of load-bearing strands $M_{ls}$. As Eq (10) describes, first scission occurs at smaller stretch as size increases. Because $\lambda_b$ shifts less, $C_p = \lambda_{first}/\lambda_b$ decreases. Further, Equation (10) formally tends to zero as $M_{ls}$ increases without bound. This extrapolation of the Gaussian tail falls outside the simulation range and eventually outside the tensile range above unit stretch. The finite-size data distinguish the first scission, which samples the tail of the initial distribution, from the collective response at the stress maximum. The size dependence of macroscopic failure remains an open question. Nevertheless, the relation in Fig. 3 therefore applies at fixed size.

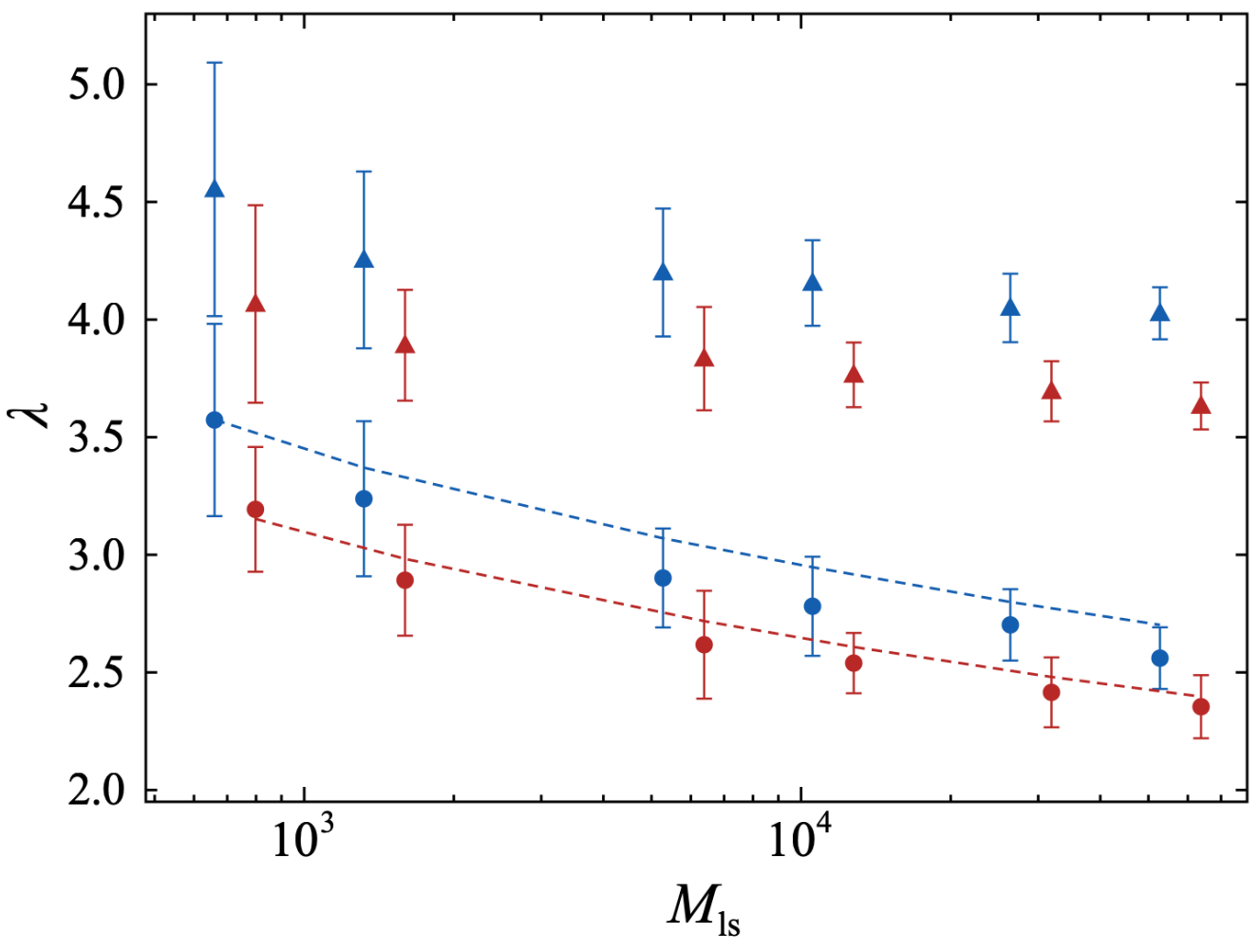

**Figure 7.** First scission (circles) and nominal stress maximum (triangles) versus $M_{ls}$ for $f = 4$. Blue and red denote $p = 0.80$ and $p = 0.95$. Symbols show means and bars show standard deviations. Dashed curves show the finite-sample half-normal estimate for first scission.

To check the underlying assumptions in the proposed extreme-value theory, Figure 8 shows whether the examined networks have Gaussian strand-length distributions and whether their extreme tails are affinely deformed. Panel (a) gives $P(r)$ for three contrasting conditions in the undeformed state. As shown in Fig. 2, the widths $w_0$ differ by more than a factor of two depending on $f$ and $p$, and the breaking length $r_c = b_c N_s$ (vertical dotted line) lies far beyond the range any strand occupies before deformation. Panel (b) plots $-\ln P$ against $r^2$ over the upper tail, on which a Gaussian tail is a straight line, with fits of both the Gaussian and the exponential form to the same range. In most conditions, and at all strains up to the first scission, the Gaussian form is favored, consistent with Eq. (5) and with isotropic Gaussian distributions of the individual Cartesian components $P(X)$, $P(Y)$, and $P(Z)$. Panels (c) and (d) exhibit the same three conditions under stretch at matched $\lambda$. Consistent with Eqs. (6) and (7) (and with the microscopic affine deformation of mean strand extensions[43], the measured distributions are well described by the affine transformation drawn by the broken curves, including in the tail governed primarily by the stretch-direction component $|X|$, dominating the first scission.

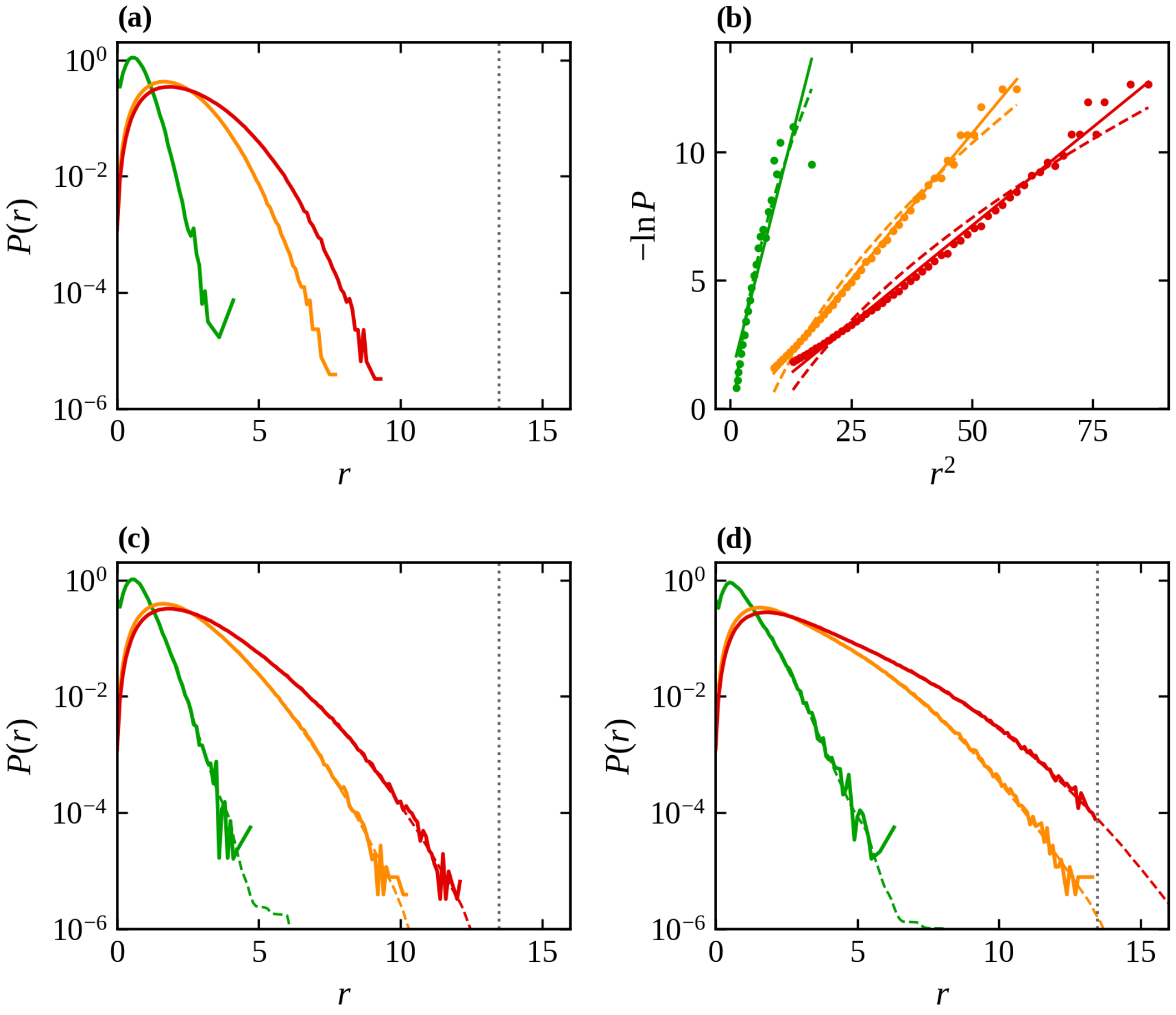

**Figure 8.** Distribution of backbone strand extensions in the undeformed state, for $f = 3, p = 0.6$ (green), $f = 5, p = 0.8$ (orange), and $f = 8, p = 0.95$ (red). (a) $P(r)$; the dotted vertical line marks $r_c = b_c N_s$. (b) The upper tail of the same distributions as $-\ln P$ against $r^2$, with Gaussian fits (solid) and exponential fits (broken). (c)(d) The same three distributions under stretch, at (c) $\lambda = 1.49$ and (d) $\lambda = 2.01$. Solid curves, measured; broken curves, the undeformed distribution mapped through the affine transformation of Eq. (6).

To visualize how individual strands deform and how stress redistribution alters the rupture sequence at the microscopic level, Figure 9 tracks the longitudinal extension $|r_{x,i}|$ and its ratio to the affine prediction, $|r_{x,i}(\lambda)|/(\lambda|X_i|)$, for a representative $f = 3, p = 0.60$ network. For clarity, only the first five strands to break (colored curves) and fifteen representative surviving strands spanning the initial $|X_i|$ distribution (grey curves) are shown. Up to $\lambda_{\text{first}}$, every strand follows the affine trajectory $|r_{x,i}| = \lambda|X_i|$ closely, confirming that the first scission is governed directly by the undeformed ground-state distribution. Immediately after the first strand breaks (red), however, the remaining network rearranges non-affinely: while several neighboring strands relax sub-affinely ($|r_{x,i}|/(\lambda|X_i|) < 1$), other strands, such as the third and fourth cuts (orange and green), whose initial pre-stretches were only about half that of the first cut, jump super-affinely to 1.5–1.6 times their affine extension and reach $r_c$ much earlier than the independent-strand model would predict. Finally, all surviving strands collapse toward zero once longitudinal percolation is lost at $\lambda_{\text{perc}}$.

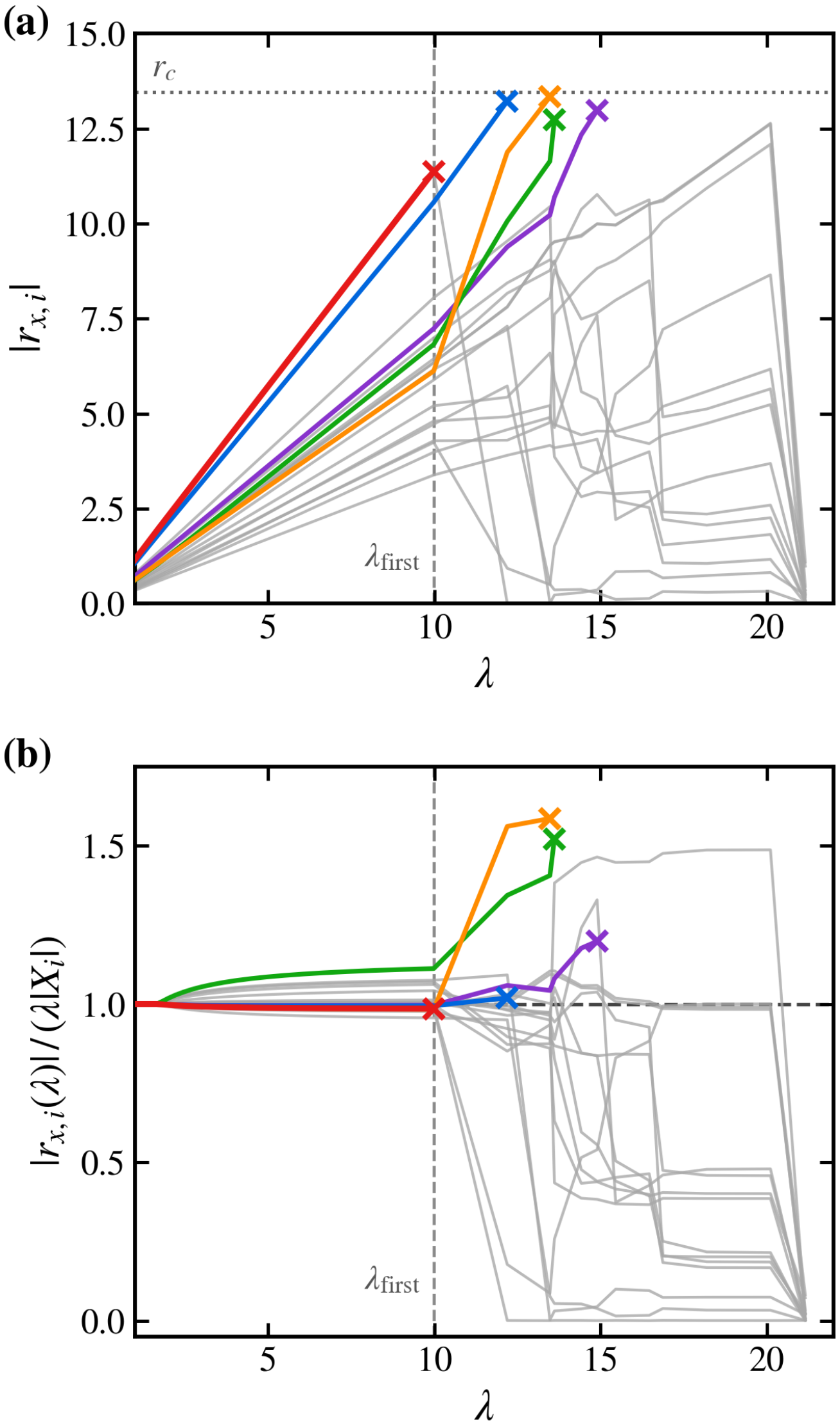

**Figure 9.** Microscopic deformation of individual strands in a representative $f = 3, p = 0.60$ network across saved configurations. (a) Longitudinal extension $|r_{x,i}|$ against stretch $\lambda$; the horizontal dotted line marks $r_c = b_c N_s$ and the vertical broken line marks $\lambda_{\mathrm{first}}$. Colored curves show the first five strands to break (crosses mark the last intact saved state before scission), and grey curves show fifteen representative surviving strands spanning the initial $|X_i|$ distribution. (b) Non-affine ratio $|r_{x,i}(\lambda)|/(\lambda|X_i|)$ for the same strands, showing strictly affine deformation (ratio near 1) before $\lambda_{\mathrm{first}}$, abrupt super-affine load pickup (ratio above 1) and sub-affine relaxation (ratio below 1) after scission, and collapse upon loss of percolation.

To test Eq. (10) against $N_s$, Figure 10 shows the results for the strand-length series. Since the bead density is fixed, $M_{\mathrm{ls}}$ decreases with increasing $N_s$, by about two orders of magnitude over the examined range. Following Eq. (10), $\lambda_{\mathrm{first}}$ in panel (a) and $\lambda_b$ in panel (b) are multiplied by $\sqrt{2\ln M_{\mathrm{ls}}}$ and divided by $\sqrt{N_s}$. With this normalization, all the results converge to a single master curve with a common $c = 0.87$. The same normalization works for $\lambda_b$, indicating that $C_p$ depends only weakly on $N_s$. This result bears on the $N_s$-dependence of $\lambda_b$ reported earlier[24,26,27]. In those studies, the apparent exponent of $\lambda_b$ against $N_s$ ranged from $1/2$ to about $0.67$, although the strand length before stretch is proportional to $N_s^{1/2}$. The effect of $M_{\mathrm{ls}}$ was not taken into account there. According to Eq. (10), the decrease of $M_{\mathrm{ls}}$ with increasing $N_s$ alone raises the apparent exponent above $1/2$. For the present strand-length series, Eq. (10) gives $0.58$ at fixed $f$ and $p$, and the fits to $\lambda_{\mathrm{first}}$ and $\lambda_b$ give $0.59$ and $0.56$, respectively. Namely, part of the reported deviation from $1/2$ comes from $M_{\mathrm{ls}}$ rather than from the strand itself, which could be one reason why the reported exponents in simulations scatter. Note that $\lambda_b$, and thus its exponent, also depends on whether it is taken from the true (or normal-stress-difference) curve or the nominal stress–strain curve and on the boundary condition of stretching[44,45].

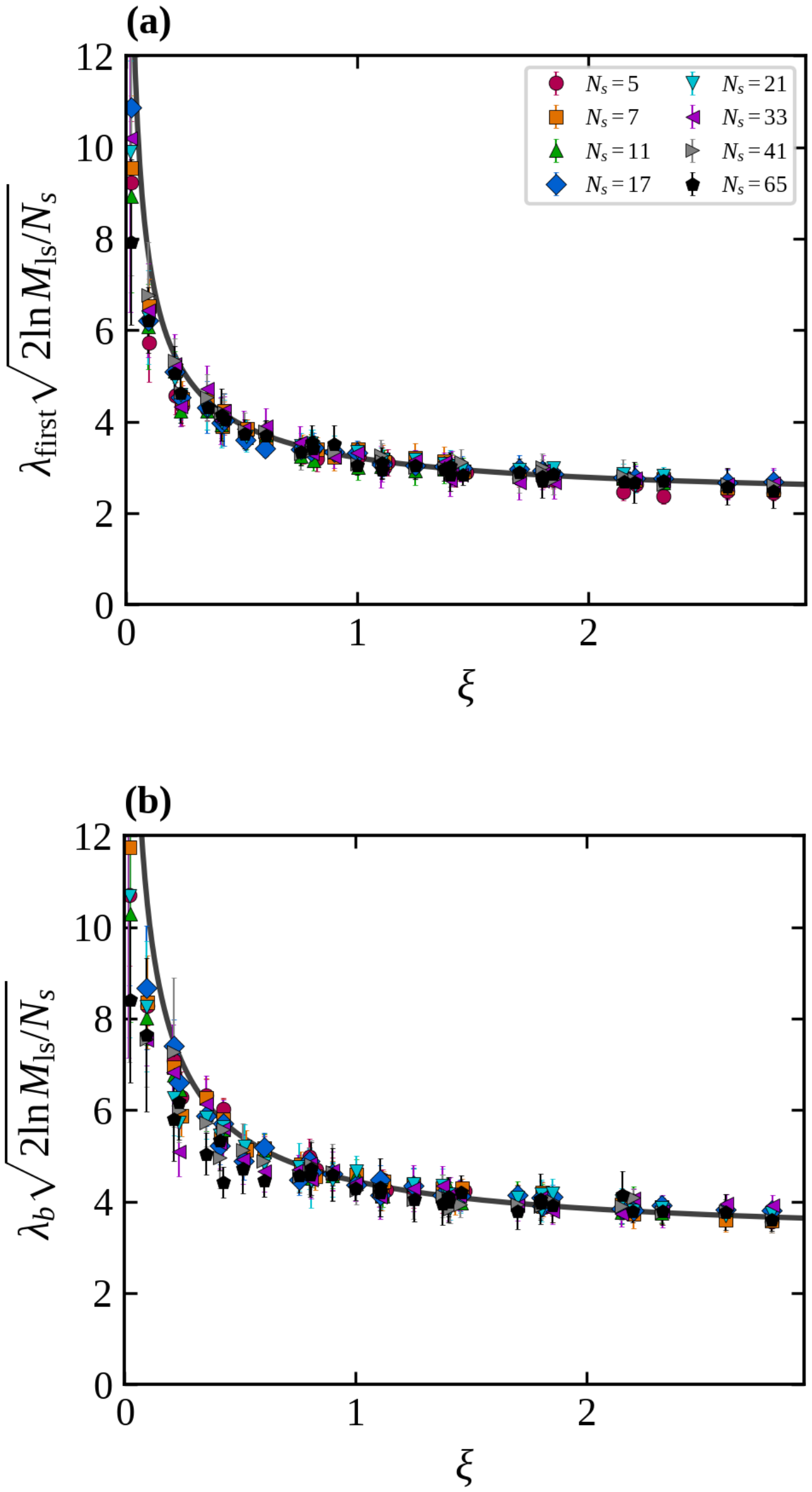

**Figure 10.** Failure stretches versus cycle-rank density for the strand-length series, multiplied by $\sqrt{2\ln M_{\text{ls}}}$ and divided by $\sqrt{N_s}$. (a) The first-scission stretch $\lambda_{\text{first}}$; (b) the stress-peak stretch $\lambda_b$. Colors and symbols denote the strand length. Error bars are standard deviations over the realizations of each condition. The curve in (a) is Eq. (10) with $c = 0.87$, and that in (b) is Eq. (10) divided by $C_p = 0.72$.

Figure 11 shows the density series. Networks with larger $\rho$ values are more stretchable than those with smaller ones, as reported earlier[23] and shown in Panels (a) and (b). In these panels, the failure stretches are normalized as in Fig. 10. Since the molecule number is fixed in this series, $M_{\text{ls}}$ hardly depends on $\rho$, and the normalization mainly removes its variation among the conditions at each density. The density dependence comes from $w_0$, as shown in Panel (c). Fitted separately at each density over $\xi \geq 0.4$, the $c$ of Eq. (9) rises monotonically with $\rho$, as shown by the filled symbols in Panel (d). The value of $c$ that describes $\lambda_{\text{first}}$ through Eq. (10) behaves differently. The curves in Panels (a) and (b) use $c$ fitted to $\lambda_{\text{first}}$ at each density, and these values, shown by the open symbols in Panel (d), decrease with increasing $\rho$. At $\rho = 8$, the two values of $c$ agree within $3\%$, and a single $c$ serves for the primary series. Away from this density, they separate in opposite directions. The reason is found in the tail of the strand-extension distribution. Panel (e) shows the undeformed distributions at the five densities, scaled by $w_0$ and shown in the form $-\ln[w_0 P(r)]$. The tail is heavier at low density relative to the distribution width; the width and the extreme are not related by a single coefficient across densities, and the difference is largest for networks made from dilute prepolymers, $\rho = 2$ and $4$. Concerning $\lambda_b$, the value of $C_p$ also depends on $\rho$; it decreases with increasing $\rho$, as shown in Panel (f). Although the observed $C_p$–$\rho$ relation is systematic, we have no theory at present.

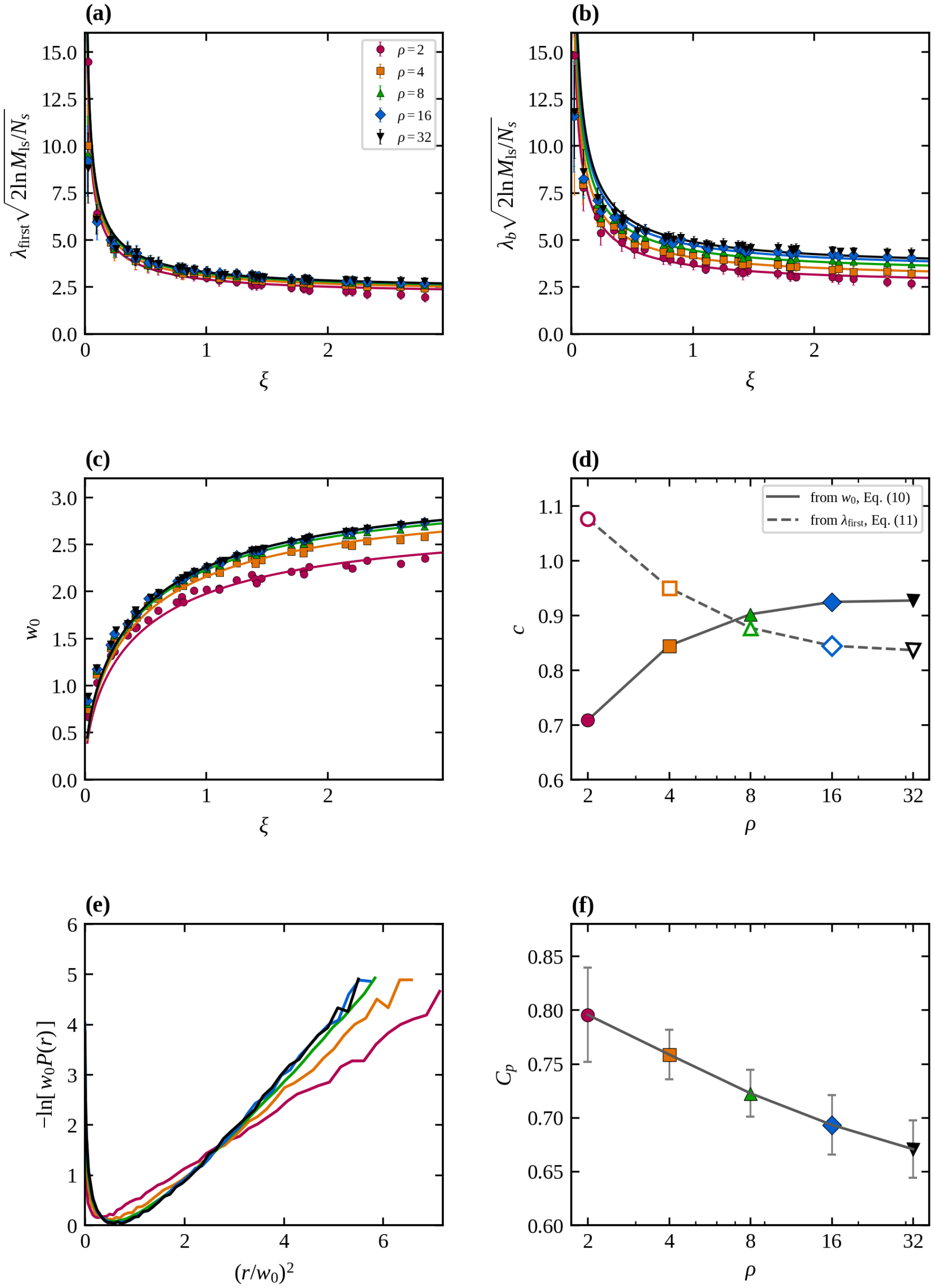

**Figure 11.** Density series. (a) The first-scission stretch $\lambda_{\text{first}}$ and (b) the stress-peak stretch $\lambda_b$ versus cycle-rank density, multiplied by $\sqrt{2\ln M_{\text{ls}}}$ and divided by $\sqrt{N_s}$. Error bars are standard deviations over the realizations of each condition. The curves are Eq. (10) with the $c$ fitted to $\lambda_{\text{first}}$ at each density in (a), and the same divided by $C_p$ in (b). (c) $w_0$ plotted against cycle-rank density; the curves are Eq. (9) with the $c$ determined from $w_0$ at each density. (d) $c$ versus the bead density $\rho$, determined from $w_0$ through Eq. (9) (filled symbols, solid line) and from $\lambda_{\text{first}}$ through Eq. (10) (open symbols,

broken line). (e) Undeformed distribution of backbone strand extensions at various $\rho$, for $f = 5, p = 0.80$, shown as $-\ln[w_0 P(r)]$. (f) $C_p$ plotted against $\rho$.

As mentioned in the Introduction, the $\lambda$–$\xi$ master curves also follow a different equation based on a mechanical model, in which a bottleneck strand is loaded in series with an effective medium[26]. The equation is in the form $\lambda_b - 1 = (\lambda_{bs} - 1)[1 + \nu_h/(1 + c'\xi)]$, where $\lambda_{bs}$, $\nu_h$, and $c'$ are parameters. Both models describe how the most extended strand reaches the critical breaking stretch; the bottleneck stretch $\lambda_{bs}$ might therefore be related to $\lambda_{\mathrm{first}}$ in the present model. However, cycle-rank dependence enters differently. In the mechanical model, $\xi$ is carried by the compliance of the surrounding medium, a property of the network under load. In the present treatment, $\xi$ is carried by $w_0$, a property of the undeformed ground state. They also differ in economy, though less than the raw parameter counts suggest. In the present theory, if the weak variation of $M_{\mathrm{ls}}$ with $\xi$ is neglected, $\lambda_b$ can be cast into a simple form as $\lambda_b = C[(\xi + 1)/\xi]^{1/2}$ with a single constant $C$, whereas the mechanical model requires two, $\lambda_{bs}$ and $\nu_h$, with $c'$ fixed. Nevertheless, the relation between the semi-macroscopic mechanical model and the presented microscopic theory remains unclear.

## 5. Conclusions

The $\lambda_b$–$\xi$ master curves established in phantom network simulations were described by the strand-extension statistics of the undeformed networks. We started from phantom network theory, where strand fluctuations are set by junction functionality at both ends, to derive a theoretical description of the breaking stretch as a function of node functionality. From $\lambda_{\mathrm{max}}$, we obtained the first-scission stretch $\lambda_{\mathrm{first}}$ using the root-mean-square extension $w_0$ in the undeformed state and considered the extreme-value statistics for the strand extension with the number of backbone strands $M_{\mathrm{ls}}$ in the system. The resulting equation quantitatively reproduces $\lambda_{\mathrm{first}}$ without any fitting parameters for phantom-network simulations when $w_0$, $M_{\mathrm{ls}}$, and the breaking strand length $b_c N_s$ are given. Then, we further converted the equation by replacing $w_0$ by $\xi$ with a fitting parameter $c$. With this parameter determined from the ground-state widths, we confirmed that the present theory reproduced the $\lambda_{\mathrm{first}}$–$\xi$ master curves. We checked the model against a few series of simulations varying $M_{\mathrm{ls}}$ and $N_s$ to confirm consistency. However, simulations varying the bead density showed that the value of $c$ describing $\lambda_{\mathrm{first}}$ differs from that describing $w_0$ away from the density of the primary series, because the tail of the strand-extension distribution becomes heavier relative to its width at low density. Nevertheless, for most of the examined cases, we found that the breaking stretch $\lambda_b$ is proportional to $\lambda_{\mathrm{first}}$ at fixed system size and bead density, and thus, the $\lambda_b$–$\xi$ relation can be cast approximately into an economical form $\lambda_b = C[(\xi + 1)/\xi]^{1/2}$ with a single fitting constant $C$.

There remain several open issues. The most critical issue is the relation between $\lambda_{\mathrm{first}}$, $\lambda_b$, and the loss of percolation $\lambda_{\mathrm{perc}}$. As shown in Fig. 5, an independent-strand affine cutoff without network rearrangement already produces a stress maximum as a baseline, but systematically overestimates $\lambda_b$ and cannot capture the loss of connectivity. Effective-resistance analysis via Foster’s theorem (Fig. 6) shows that the same topological cycle-rank factor governing $w_0$ also sets the characteristic stress-release amplification $A_F = (1 - \langle \ell_e \rangle)^{-1} \approx (\xi + 1)/\xi$ after scission, which accounts for much of the systematic variation in $C_p$ across network connectivity as $C_p \approx 0.71 + 0.004\, A_F$, while individual-strand trajectories directly illustrate the transition from affine stretching to super-affine load pickup after the first cut. Clarifying the sequential cascade dynamics, topological position of broken strands, and their creation history requires dedicated trajectory analysis. The peak stretch decreases more slowly with size than the first-scission stretch over the completed series. A mesoscopic description connecting these observations to the system-size scaling of ultimate failure and a Lake–Thomas-type macroscopic argument[46,47] is necessary. The present harmonic phantom model deliberately isolates connectivity and constrained-fluctuation effects from local bead packing, finite chain extensibility (such as Langevin or FENE springs), and topological entanglements; extending this framework to Kremer–Grest phantom and entangled networks, as well as connecting it to spatial branching approaches[48,49], will be pursued in future work.

## Acknowledgements

YM was partly supported by the Eno Foundation and JSPS KAKENHI (26H02291).